# A broadband superconducting rectenna based on nonreciprocal transport in infinite-layer nickelates

Yuda Zhang[1,2,†], Xiaofang Fu[3,4,†], Jinwen Guo[1,2], Xu Han[5], Junlong Wu[3,4], Qiang Ma[1,2], Xiangyu Cao[1,2], Yingming Xie[6], Enze Zhang[7*], Liang Qiao[3,4*], Faxian Xiu[1,2,8,9*]

[1]State Key Laboratory of Surface Physics and Department of Physics, Fudan University, Shanghai 200433, China

[2]Shanghai Research Center for Quantum Sciences, Shanghai 201315, China

[3]State Key Laboratory of Electronic Thin Films and Integrated Devices, University of Electronic Science and Technology of China, Chengdu, China

[4]School of Physics, University of Electronic Science and Technology of China, Chengdu, China

[5]Department of Chemistry, National University of Singapore, Singapore 117543, Singapore

[6]RIKEN Center for Emergent Matter Science (CEMS), Wako, Saitama, Japan

[7]National Laboratory of Solid State Microstructures, Collaborative Innovation Center of Advanced Microstructures, School of Physics, Nanjing University, Nanjing, 210093, China

[8]Institute for Nanoelectronic Devices and Quantum Computing, Fudan University, Shanghai 200433, China

[9]Zhangjiang Fudan International Innovation Center, Fudan University, Shanghai 201210, China

[†]These authors contributed equally to this work

[*]Correspondence and requests for materials should be addressed to F. X. (E-mail: Faxian@fudan.edu.cn), L. Q. (E-mail: liang.qiao@uestc.edu.cn), and E. Z. (E-mail: enzezhang@nju.edu.cn)

## Abstract:

**Superconducting microwave rectifiers that combine low dissipation, broadband operation and nanoscale integration are desirable for cryogenic sensing, quantum-circuit readout and energy-autonomous wireless detection. Infinite-layer nickelates, as a recently discovered family of unconventional superconductors, offer a unique setting for exploring nonlinear superconducting responses in the presence of epitaxial strain, interfacial asymmetry, and strong electronic correlations. Here, we report the observation of nonreciprocal superconducting transport and a broadband radiofrequency rectifying sensor in $Nd_{0.8}Sr_{0.2}NiO_2$ thin-film devices. Harmonic transport measurements reveal pronounced second-harmonic resistance signals under in-plane magnetic fields, showing odd magnetic-field symmetry and a strong enhancement near the superconducting transition. The temperature- and field-dependent nonreciprocal coefficient reveals a crossover from vortex-motion-dominated transport to fluctuation-induced paraconductivity, enabling a phenomenological nonlinear transport phase diagram. Building on this nonlinear superconducting response, we demonstrate a nickelate superconducting rectenna that converts microwave excitation into a measurable DC voltage, operating as a broadband electromagnetic sensor up to 34.6 GHz and at incident powers down to a few μW. These results establish infinite-layer nickelates as a versatile materials system for nonlinear superconducting transport and for broadband, ultralow-power cryogenic**

**electromagnetic sensing, with promising applications in ambient-RF energy harvesting.**

## 1. Introduction

Nonreciprocal transport, characterized by current-direction-dependent electrical responses, has attracted extensive attention in systems with broken inversion and time-reversal symmetries[1–5]. In superconductors, the interplay among spin-orbit coupling, magnetic fields, superconducting fluctuations, and vortex dynamics can generate pronounced nonlinear transport behaviors, including nonreciprocity[6–9] and superconducting diode effects[10–13]. Theoretically, superconducting nonreciprocal transport can arise from asymmetric vortex motion, fluctuation-induced paraconductivity, and unconventional pairing states in non-centrosymmetric superconductors[14,15]. Owing to the strong nonlinearity of superconducting condensates and fluctuation regimes, such systems also provide a natural platform for radiofrequency (RF) rectification[16–18], in which alternating electromagnetic signals are converted into measurable direct current (DC) voltages. Compared with conventional semiconductor rectifiers, superconducting rectifiers exhibit high sensitivity, low dissipation, and broadband microwave response, making them promising for high-frequency detection, cryogenic electronics, and wireless energy-harvesting applications. Therefore, investigating nonreciprocal transport in emerging superconductors is of both fundamental and technological importance. Yet translating nonreciprocal superconducting transport into a practical broadband sensor remains challenging: existing demonstrations are confined to low frequencies, narrow bandwidths, or bespoke lithography, leaving a clear performance gap for broadband, field-tunable, ultralow-power electromagnetic detection that could feed energy-autonomous wireless sensing and ubiquitous radiofrequency monitoring.

The discovery of superconductivity in infinite-layer nickelates has opened a new avenue for exploring unconventional superconductivity beyond the cuprate paradigm[19–23]. Among these materials, the hole-doped infinite-layer nickelate $Nd_{0.8}Sr_{0.2}NiO_2$ has attracted particular attention due to its structural similarity to high-$T_c$ cuprates. Yet, it exhibits substantial differences in electronic structure, orbital hybridization, and correlation effects[24,25]. Since the first report of superconductivity in doped $NdNiO_2$ thin films, extensive studies have focused on elucidating the pairing mechanism and the role of multi-orbital physics in this system[26–29]. Experimental investigations have revealed several unconventional features, including magnetism[30], superconducting fluctuations[29,31], and sensitivity to strain and dimensionality[21,32,33], showing that nickelates host a highly correlated and electronically tunable superconducting state. Beyond superconductivity itself, increasing attention has been devoted to the symmetry-breaking phenomena in infinite-layer nickelates. Recent experimental and theoretical studies have suggested that symmetry breaking, charge-ordered tendencies, and electronic nematicity may emerge in $Nd_{1-x}Sr_xNiO_2$-based systems[34,35,31,28]. Particularly relevant to nonreciprocal transport, polar discontinuities and structural reconstructions at nickelate/oxide interfaces can give rise to locally inversion-asymmetric electronic environments[24], where Rashba-type spin-orbit coupling has been theoretically predicted[36]. The combination of interfacial inversion-symmetry breaking, spin-orbit coupling, and quasi-two-dimensional superconductivity makes infinite-layer nickelates a promising platform for exploring magnetic-field-induced nonreciprocal superconducting transport and its potential for RF rectification. Microscopically, the required inversion asymmetry may arise from the polar discontinuity and structural reconstruction at the nickelate/oxide interface[24], while theoretical predictions of Rashba-type spin-orbit coupling in related nickelate heterostructures[36] suggest a possible interfacial contribution to the observed nonreciprocity and opportunities for tailoring sensor performance through interface engineering.

In this study, we report the nonreciprocal transport in the superconducting fluctuation region and broadband RF rectification of the infinite-layer nickelate $Nd_{0.8}Sr_{0.2}NiO_2$ thin film. By analyzing the temperature- and magnetic field- dependent nonreciprocal coefficient, a nonlinear transport phase diagram is constructed. Based on the nonreciprocal transport in the infinite-layer nickelates, we realize a superconducting rectenna device capable of broadband signal detection up to 34.6 GHz and low microwave power detection in the μW regime. Our work establishes infinite-layer nickelates as a promising platform for developing superconducting microwave detection, rectification, and nonreciprocal quantum devices.

## 2. Results

### 2.1. Nonreciprocal transport in infinite-layer nickelate $Nd_{0.8}Sr_{0.2}NiO_2$

The infinite-layer nickelate thin film $Nd_{0.8}Sr_{0.2}NiO_2$ was grown on a lanthanum strontium aluminium tantalate (LSAT) substrate, and a two-unit-cell $SrTiO_3$ capping layer was deposited as the capping layer. Figure 1a shows the crystal structure of the infinite-layer nickelate $Nd_{0.8}Sr_{0.2}NiO_2$, and Figure 1b illustrates the device geometry and transport measurement configuration. Electrical transport measurements were performed on the thin-film device with the current applied along the in-plane direction, while the magnetic field was rotated in either the *xy*- or *yz*-plane, as illustrated in Figure 1b. Figure 1c shows the X-ray diffraction patterns of the $Nd_{0.8}Sr_{0.2}NiO_3$ precursor and the reduced $Nd_{0.8}Sr_{0.2}NiO_2$ film. The emergence of the $Nd_{0.8}Sr_{0.2}NiO_2$ (001) and (002) reflections confirms the formation of the infinite-layer phase after topotactic reduction. The optical image of the nickelate thin film and the X-ray diffraction rocking curves of the $Nd_{0.8}Sr_{0.2}NiO_3$ precursor and reduced $Nd_{0.8}Sr_{0.2}NiO_2$ film are shown in Supplementary Fig. S1, further demonstrating the good crystalline quality of the film. Figure 1d shows the superconducting transition of the grown sample. The superconducting transition onset temperature is 12.1 K, defined by the crossing of the linear extrapolation of the metallic and superconducting states. The inset of Figure 1d shows the temperature-dependent resistance over a broad temperature range. Figure 1e displays the magnetic-field-angle dependent upper critical field of the infinite-layer nickelate. $\alpha$ was defined as the angle between the magnetic field and the *z*-axis. The light blue dashed line and red solid line correspond to the 3D anisotropy mass model ($B_c(\alpha) = B_{c\perp}B_{c\parallel}/({B_{c\perp}}^2\sin^2(\alpha) + {B_{c\parallel}}^2\cos^2(\alpha))^{1/2}$) and 2D Tinkham model ($(B_c(\alpha)\sin(\alpha)/B_{c\parallel})^2 + |B_c(\alpha)\cos(\alpha)/B_{c\perp}| = 1$) fitting[37], respectively. The sharp peak around 90° fits well with the Tinkham model, indicating the two-dimensional nature of superconductivity. Figure 1f shows the in-plane upper critical field as a function of temperature. The amber, sage green, and light blue dots correspond to critical magnetic fields defined by 10%, 50%, and 90% of the normal-state resistance. The temperature-dependent in-plane $B_{C2}$ agrees with the 2D Ginzburg-Landau (G-L) formula[38]

$$B_c(T) = \frac{\sqrt{12}\Phi_0}{2\pi\xi_{G-L}(0)d_{SC}}\left(1 - \frac{T}{T_C}\right)^{\frac{1}{2}},$$

in which $\Phi_0$ stands for the flux quantum, $\xi_{G-L}(0)$ is the G-L coherence length at zero temperature, and $d_{SC}$ is the superconductor’s thickness. The consistency between the G-L formula fitting and the experimental data further confirmed the 2D superconductivity of the $Nd_{0.8}Sr_{0.2}NiO_2$ thin film.

The basic transport properties of the $Nd_{0.8}Sr_{0.2}NiO_2$ thin film are consistent with previous reports, confirming the high quality of the superconducting sample. After characterizing the superconducting transition and anisotropic critical fields, we further investigated the nonreciprocal transport properties through first- and second-harmonic measurements. Figure 2a schematically summarizes the proposed mechanism for the observed nonreciprocal superconducting transport. In the low-temperature vortex-motion regime (i), the system undergoes a Berezinskii-Kosterlitz-Thouless (BKT) transition, and vortices generated under in-plane magnetic fields are driven by the transport current. The out-of-plane polarity potentially arising from nonuniform topochemical reduction can break inversion symmetry and may give rise to asymmetric vortex dynamics. In our recent work, scanning SQUID measurements on $Nd_{1-x}Sr_xNiO_2$ thin films revealed spatially inhomogeneous superfluid density and local superconducting transition temperatures, providing experimental evidence for a nonuniform superconducting landscape in this material[39]. Furthermore, asymmetric residual oxygen distributions near the interfaces have recently been observed in $La_{0.8}Sr_{0.2}NiO_2$ superlattices, suggesting that nonuniform topochemical reduction can induce structural inversion asymmetry in infinite-layer nickelates[40]. For positive current ($j_+$), vortices are driven through regions with higher vortex density and stronger dissipation, resulting in a larger resistance. When the current direction is reversed ($j_-$), the effective vortex dissipation is reduced, and the resistance becomes smaller. Such direction-dependent vortex motion therefore provides a possible origin of the nonreciprocity in $Nd_{0.8}Sr_{0.2}NiO_2$ thin films.

At higher temperatures (ii), superconducting order-parameter fluctuations become dominant and induce a paraconductivity regime, in which Cooper pairs are transiently formed, transported, and broken. The same nonuniform reduction can also introduce spatial variations in the amplitude of the superconducting order parameter. Consequently, the fluctuating superconducting response is enhanced for $j_+$, giving rise to a larger resistance, whereas the fluctuations and the corresponding resistance are weakened for $j_-$. These two regimes, vortex-motion-dominated transport at low temperatures and fluctuation-induced paraconductivity at higher temperatures, provide a phenomenological framework for understanding the nonlinear transport phase diagram. Guided by this picture, Figures 2b and 2c present the temperature-dependent first-harmonic resistance $R^{\omega}$ and second-harmonic resistance $R^{2\omega}$ under different in-plane magnetic fields. The first-harmonic resistance exhibits a systematic suppression of superconductivity with increasing magnetic field, while the $R^{\omega}(B)$-$T$ curves nearly overlap with the corresponding $R^{\omega}(-B)$-$T$ curves, indicating that the linear response remains symmetric under magnetic-field reversal. In contrast, $R^{2\omega}$ displays a pronounced antisymmetric behavior with respect to the magnetic field, namely $R^{2\omega}(B) = -R^{2\omega}(-B)$, which is a hallmark of nonreciprocal transport. The nonlinear response becomes most pronounced near the superconducting transition, suggesting a close relationship between superconducting fluctuations and the emergence of nonreciprocity.

Figures 2d and 2e further show the magnetic-field dependence of $R^{\omega}$ and $R^{2\omega}$ at different temperatures. The first-harmonic resistance exhibits the expected symmetric magnetoresistance behavior and gradually evolves from a zero-resistance superconducting state to a finite-resistance state as the temperature increases. Meanwhile, the second-harmonic resistance develops a clear odd-symmetric magnetic-field dependence, with the signal amplitude strongly enhanced near the superconducting transition temperature. Such behavior suggests that the nonlinear transport may involve magnetic-field-assisted symmetry breaking and superconducting nonequilibrium dynamics, including vortex motion and superconducting fluctuations. The nonreciprocal transport in the $Nd_{0.8}Sr_{0.2}NiO_2$ thin film can be further quantified by calculating the nonreciprocal coefficient $\gamma$, defined as $\gamma = \sqrt{2}R^{2\omega}/BR^{\omega}I_{xx}$, where $I_{xx}$ is the root-mean-square amplitude of the AC excitation current[16]. Figure 2f shows the magnitude $|\gamma|$ as a function of temperature under different magnetic fields. Under high magnetic fields, $|\gamma|$ decreases monotonically with increasing temperature, whereas under low magnetic fields, two distinct descending segments can be resolved. The inset of Figure 2f shows that the high-temperature response can be described by the paraconductivity contribution, while the low-temperature response is consistent with the vortex-motion contribution. The evolution of $|\gamma|$ with temperature and magnetic field allows us to construct the phenomenological nonlinear transport phase diagram shown in Figure 2g. At low temperatures and low magnetic fields, the first-harmonic resistance remains zero, corresponding to the superconducting state. With increasing temperature or magnetic field, the system enters a vortex-liquid regime, where thermally excited vortices and antivortices may give rise to vortex-motion-dominated nonreciprocal transport. At higher temperatures and magnetic fields, order-parameter fluctuations dominate the superconducting response and generate paraconductivity-driven nonreciprocity. Once the superconducting order parameter is fully suppressed, the nonreciprocal transport also vanishes. These results provide further insight into the superconducting phase evolution of infinite-layer nickelates through their nonlinear transport response and identify the operating regime for RF rectification.

## 2.2. Angular-dependent nonreciprocal transport in infinite-layer nickelates

Figure 3 presents the angular-dependent linear and nonlinear transport properties of $Nd_{0.8}Sr_{0.2}NiO_2$ thin films under a magnetic field of 9 T. For the magnetic field rotating within the *yz* plane (Figure 3a), the first-harmonic resistance exhibits a pronounced two-fold symmetry (Figure 3b). The resistance reaches its maximum when the magnetic field is parallel to the out-of-plane direction of the film, while it is strongly suppressed when the field contains a significant in-plane component. Such behavior is consistent with the strong sensitivity of two-dimensional superconductivity to a perpendicular magnetic field, indicating the quasi-two-dimensional nature of superconductivity in the sample. In contrast, the second-harmonic resistance shows a highly anisotropic angular dependence (Figure 3c), with sharp peaks appearing around 90° and 270°. Similar sharp angular features have been reported in two-dimensional interfacial superconductors, highlighting the strong sensitivity of nonreciprocal transport to small out-of-plane magnetic-field components[41]. The redistribution of the in-plane and out-of-plane magnetic-field components thus provides an effective means of modulating the nonlinear transport response. The strong angular selectivity offers a direct experimental knob: by controlling the out-of-plane field component, one can switch the nonreciprocal response on and off, a feature relevant for field-programmable cryogenic sensing elements.

Furthermore, when the magnetic field is rotated within the *xy* plane (Figure 3d), the first-harmonic resistance shows a four-fold modulation (Figure 3e), consistent with the in-plane magnetoresistance anisotropy previously reported in $Nd_{0.8}Sr_{0.2}NiO_2$ superconducting films[35]. In contrast, the second-harmonic resistance exhibits an approximately sinusoidal angular dependence (Figure 3f), which can be understood by the relative angle between the current direction and the magnetic field. Such angular dependence is consistent with the nonreciprocal transport observed in inversion-asymmetric two-dimensional systems[40,42], where the nonlinear resistance can be phenomenologically described by a term proportional to $\boldsymbol{I} \cdot (\boldsymbol{P} \times \boldsymbol{B})$, with $\boldsymbol{P}$ representing a possible out-of-plane polar axis. Accordingly, the nonreciprocal response reaches its maximum when the magnetic field is perpendicular to the current direction and becomes nearly zero when the two are parallel. It is worth noting that the maximum position deviates slightly from 0°, which may originate from a small residual out-of-plane magnetic-field component during the rotation process, giving rise to an additional contribution to the nonreciprocal transport. Overall, these results demonstrate that the nonlinear transport in $Nd_{0.8}Sr_{0.2}NiO_2$ is closely related to its two-dimensional superconducting characteristics and exhibits strong orientation dependence, providing important experimental evidence for controlling nonreciprocal transport in nickelate superconductors.

## 2.3. RF rectification in an infinite-layer nickelate rectenna device

Based on the nonreciprocal transport in infinite-layer nickelates, we next evaluate the RF rectification performance of the device. Figure 4a shows the measurement geometry for the DC sensing in the infinite-layer nickelate device. We fabricated a nano-resistor as an electromagnetic-wave emitter. The AC signal ($P_{RF}$ = 0 dBm, f = 2.05 GHz) is applied directly to the emitter, and the DC response is collected from the infinite-layer nickelate thin film via a nanovoltage meter. Figures 4b and 4c show the DC response of the nickelate device under varying temperatures and magnetic fields, respectively. Since the switching of the temperature or magnetic field would induce an external radio signal inside the chamber and result in an additional symmetric DC response, all the data are antisymmetrized to exclude other minor effects. The field- and temperature-dependent DC responses exhibit similar characteristics to those of the second-harmonic resistance (Figures 2c and e), suggesting a close correlation between nonreciprocal transport and DC rectification. The response of the infinite-layer nickelate device under AC excitation can be described as[16]

$$\mathrm{V} = \sqrt{2}R_0I_0\sin(\omega t) + \gamma B R_0 {I_0}^2 \sin\left(2\omega t - \frac{\pi}{2}\right) + \gamma B R_0 {I_0}^2,$$

where the first term is the first harmonic term, the second term is the second harmonic term, and the third term is the DC term. According to this equation, the nonreciprocal ($2\omega$) term and the DC term share the same factor. Thus, the second harmonic signal in nonreciprocal transport and the DC response in RF sensing should share the same behavior under varying temperatures and magnetic fields.

The DC sensing of the infinite-layer nickelate device enables a superconducting rectenna geometry (Figure 4d). Figure 4e shows the dynamic behavior of the nickelate device under electromagnetic-wave excitation. The switching AC signal modulates the DC response. The stable and repeatable response reveals the potential of this device for RF detection. The slight DC response when the AC signal was switched off may be associated with background signals, including environmental fluctuations. To evaluate the output power of the rectifier, we connected a load resistance to the sample and measured the output voltage (Figure 4d). Figure 4f shows the output power of the infinite-layer nickelate rectifier under various load resistances. The maximum output power occurs when the load resistance is comparable to the sample resistance, around 350 Ω. The evolution of the output power under different load resistances fits the theoretical rectification power drawn in sage green. These dynamic responses and load-dependent output-power measurements demonstrate the feasibility of infinite-layer nickelates for superconducting rectification and low-temperature energy-harvesting applications.

## 2.4. Broadband RF detection in an infinite-layer nickelate rectenna

Detection bandwidth is a crucial benchmark for cryogenic sensors. We conducted RF detection measurements up to 40 GHz and found that the DC response in the infinite-layer nickelate rectenna remains up to 34.6 GHz (Figure 5a). This demonstrated operating frequency exceeds those reported for representative earlier superconducting rectifiers, including the $NbSe_2$ antenna (up to 0.9 GHz)[16], the $CsV_3Sb_5$ Josephson diode (up to 4 GHz)[43], and vortex rectennas driven by ambient electromagnetic fluctuations[18], establishing infinite-layer nickelates as a platform for tens-of-gigahertz nonlinear microwave sensing. Crucially, the highest detectable frequency is not limited by the intrinsic material response but by the bandwidth of our home-made RF emitter; the discrete spectral features arise from the emitter response rather than the sample (Supplementary Note 5), indicating that the intrinsic cutoff likely extends well beyond 34.6 GHz. The broadband, ultralow-power response makes the nickelate rectenna promising for high-frequency wireless sensing, cryogenic electromagnetic detection, and superconducting quantum-circuit readout. The switchable, stable DC response at selected frequencies (Fig. 5b) confirms that the rectified signal originates from the input RF rather than environmental fluctuations.

A second key metric for a practical sensor is the detection threshold for low-power signals. In Figure 5c, we resolve a non-zero DC response down to −20 dBm input at four selected frequencies. The DC response of the rectenna increases with increasing RF signal at low power. At high power, the growth rate of the DC response decreases, and the response drops for the 2.05 GHz signal. This might correspond to the heating effect induced by the RF input. A zoom-in of the power-dependent DC response at the low-power range is shown in Figure 5d. The dotted lines mark the linearly scaled DC response. Under ultralow power, the response deviates from the linear relation, which marks the detection limit of the rectenna device. The lowest detection power is 0.3 mW for the 3.6 GHz RF signal. However, attenuation in the wiring and emission was not accounted for, and the actual RF signal applied to the sample was much lower than the input power. By measuring the attenuation between two RF emitters (Figure S8), we estimate that the attenuation of the RF signal in the wiring and emission is approximately 15-20 dB around 3.6 GHz, suggesting that the $Nd_{0.8}Sr_{0.2}NiO_2$ rectenna is capable of microwave detection down to incident powers on the order of a few μW.

To contextualize the present device as a sensor, we summarize representative superconducting rectifiers under external RF excitation or ambient electromagnetic fluctuations (Supplementary Note 6, Table S1). Compared with the $NbSe_2$ antenna (5–900 MHz) and the $CsV_3Sb_5$ Josephson diode (up to 4 GHz) listed in Table S1, the nickelate rectenna demonstrates RF-to-DC conversion up to 34.6 GHz in a comparatively simple epitaxial geometry, with in-plane-field tunability and electrical power delivery to an external load. We further estimate the responsivity in Supplementary Note 7; the device achieves a responsivity of $10^{-2}$–$10^{-1}$ V $W^{-1}$. The combination of μW-level sensitivity, magnetic-field-tunable nonreciprocity, and a bandwidth advantage over prior superconducting rectifiers defines a distinct performance regime for cryogenic microwave sensing and ambient-RF energy harvesting.

# 3. Conclusion and outlook

In summary, we have established nonreciprocal superconducting transport and broadband radiofrequency rectification in the infinite-layer nickelate $Nd_{0.8}Sr_{0.2}NiO_2$. Harmonic transport measurements reveal a pronounced, magnetic-field-antisymmetric second-harmonic response strongly enhanced near the superconducting transition, and its temperature- and field-dependent evolution is consistent with a crossover from vortex-motion-dominated transport to fluctuation-induced paraconductivity, as captured in a phenomenological nonlinear transport phase diagram. Exploiting this nonlinear response, we realize a nickelate superconducting rectenna that converts externally coupled microwave excitation into a measurable DC voltage.

Looking ahead, recent advances in superconducting rectifiers have realized AC-to-DC conversion in superconducting diode bridges[17,44], nonreciprocal RF sensing in superconducting antennas[16], and quantized microwave rectification in Josephson diodes[43]. While these approaches operate through different physical mechanisms, the present demonstration of rectification at frequencies up to 34.6 GHz extends nonreciprocal superconducting microwave-to-DC conversion into the tens-of-gigahertz regime. Together with its low-power RF response, magnetic-field-tunable nonreciprocity, and measurable electrical power delivered to an external load, this result highlights the potential of infinite-layer nickelates for high-frequency cryogenic microwave sensing and localized RF-to-DC energy conversion. Further advances in microwave coupling, impedance matching, and device architecture, together with improvements in output power and conversion efficiency, will be essential for practical applications. These developments could facilitate the integration of infinite-layer nickelates into future cryogenic microwave electronics and energy-harvesting technologies.

## 4. Experimental Section

**4.1 Crystal growth and characterization.** The $Nd_{0.8}Sr_{0.2}NiO_2$ films with an infinite-layer structure are prepared by topochemical reduction of perovskite $Nd_{0.8}Sr_{0.2}NiO_3$ films (thickness about 10 nm) with a $SrTiO_3$ capping layer. The precursor $Nd_{0.8}Sr_{0.2}NiO_3$ films are deposited on the LSAT single-crystal substrates by pulsed laser deposition using a 248 nm KrF laser. The substrate temperature is controlled at 620 °C with an oxygen pressure of 200 mTorr during the deposition. A laser fluence of 1 $J/cm^2$ was used to ablate the target, and the size of the laser spot is about 3 $mm^2$. After deposition, the samples were cooled down at the same oxygen pressure at a rate of 10 °C/min. To obtain the infinite-layer phase, the samples were sealed in the quartz tube together with 0.1 g $CaH_2$. The pressure of the tube was about 0.3 mTorr. Then, the tube was heated up to 300 °C in a tube furnace, held for 2 h, and naturally cooled down with a ramp rate of 10 °C/min. The characterization of the high quality of our samples can be found in the Supplementary Information.

**4.2 Nonreciprocal transport measurement.** $Nd_{0.8}Sr_{0.2}NiO_2$ was electrically connected to the sample holder by directly bonding Al wires to the film using a wire bonder. The ultrasonic bonding process allowed the Al wires to penetrate the capping layer and establish electrical contact with the sample. Low-temperature transport measurements were performed in a 9 T Quantum Design DynaCool system. For the AC measurements, a Keithley 6221 was used as the current source, while a Stanford Research Systems SR860 lock-in amplifier was used to detect the first- and second-harmonic voltages, $V^{\omega}$ and $V^{2\omega}$, respectively.

**4.3 RF detection measurement.** The radio-frequency signal was generated from a Ceyear 1466G analog signal generator, which provides excellent phase noise performance and frequency stability. A nano-fabricated resistor was used as the RF signal emitter. The DC response was measured using a Keithley 2182 nanovoltage meter. The attenuation of the emitter and wiring was determined by a Ceyear 3671D vector network analyzer.

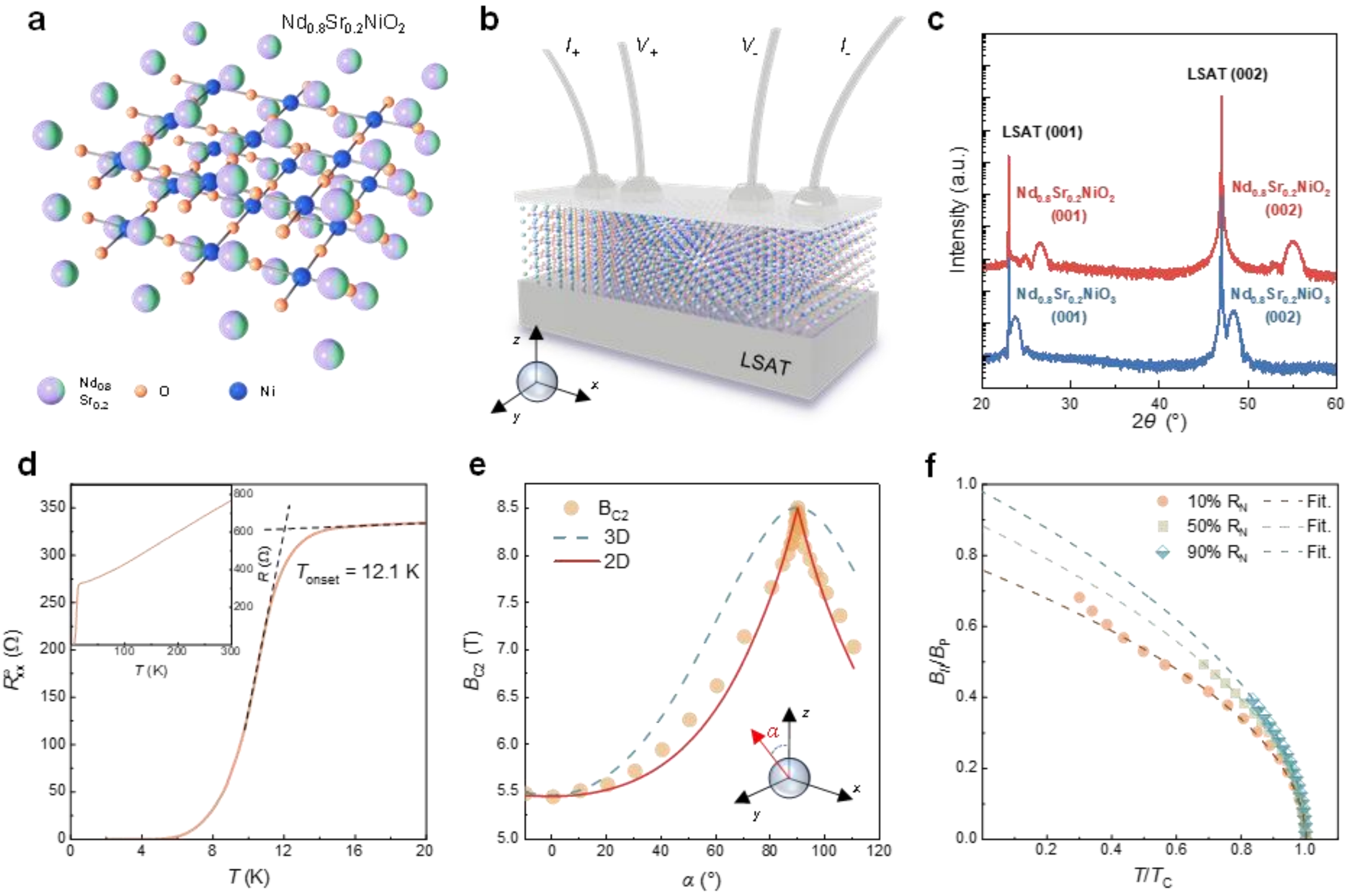

**Figure 1. Device architecture and superconducting characterization of the infinite-layer nickelate $Nd_{0.8}Sr_{0.2}NiO_2$.** **a.** Crystal structure of the infinite-layer nickelate $Nd_{0.8}Sr_{0.2}NiO_2$. **b.** Schematic diagram of the measurement setup. Four-terminal electrical contacts were made by directly bonding Al wires to the film using a wire bonder. An infinite-layer $Nd_{0.8}Sr_{0.2}NiO_2$ thin film was grown on an LSAT substrate, and a two-unit-cell-thick $SrTiO_3$ capping layer was deposited on top. An in-plane current was applied, while the magnetic field was rotated in either the $xy$- or $yz$-plane. **c.** X-ray diffraction patterns of the $Nd_{0.8}Sr_{0.2}NiO_3$ precursor and the reduced $Nd_{0.8}Sr_{0.2}NiO_2$ film, confirming the formation of the infinite-layer phase after topotactic reduction. **d.** Superconducting transition of the infinite-layer nickelate $Nd_{0.8}Sr_{0.2}NiO_2$. The transition onset temperature is 12.1 K. Inset: temperature-dependent resistance over a large temperature range. **e.** The upper critical field of $Nd_{0.8}Sr_{0.2}NiO_2$ as a function of the magnetic field direction. The data were measured at 5 K, and the $B_{C2}$ was defined as the magnetic field at which the resistance reached 50% of the normal-state resistance. The light blue dotted line and red solid line correspond to the 3D anisotropy mass model and 2D Tinkham model, respectively. The fitting reveals the 2D nature of the superconductivity in $Nd_{0.8}Sr_{0.2}NiO_2$. Inset: the measuring geometry of the sample. $\alpha$ was defined as the deviation from the $z$-axis. **f.** In-plane upper critical field as a function of temperature. The amber, sage green, and light blue dots correspond to magnetic fields for 10%, 50%, and 90% of the normal-state resistance. The temperature is normalized to the critical temperature, and the magnetic field is normalized to the Pauli-limit magnetic field, $B_{\mathrm{P}} = 1.86\ T_{\mathrm{C}}$. The dotted lines are fits based on the 2D G-L formula.

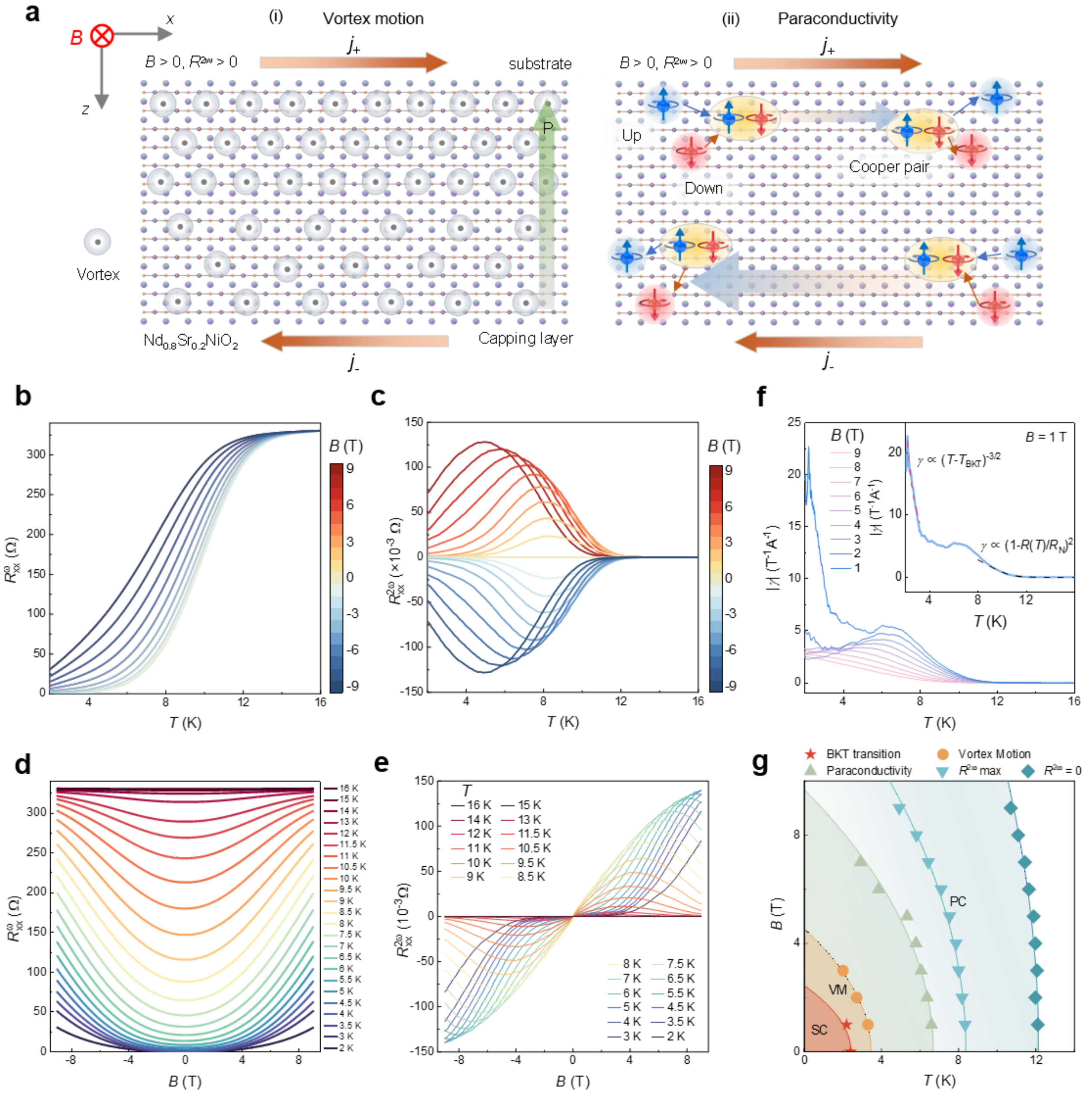

**Figure 2. Nonreciprocal transport and phase diagram of $Nd_{0.8}Sr_{0.2}NiO_2$. a.** Schematic illustration of the proposed nonreciprocal transport mechanisms in superconducting infinite-layer nickelates, including the vortex-motion regime (i) and the paraconductivity regime (ii). **b.** Temperature-dependent first-harmonic resistance under different in-plane magnetic fields. **c.** Temperature-dependent second-harmonic resistance under different in-plane magnetic fields. **d.** Magnetic field-dependent first-harmonic resistance under different temperatures. **e.** Magnetic field-dependent second harmonic resistance at different temperatures. The second harmonic resistance is antisymmetric under opposite magnetic fields. **f.** The magnitude of the nonreciprocal coefficient $|\gamma|$ as a function of temperature under different magnetic fields. Under high magnetic fields, $|\gamma|$ decreases monotonically as temperature increases, while under low magnetic fields, the coefficient shows two descending segments as temperature changes. Inset: fitting of the nonreciprocal coefficient under a 1 T magnetic field. The red dotted line corresponds to the fitting of vortex motion-induced nonreciprocal transport. The black dotted line corresponds to the fitting of paraconductivity-induced nonreciprocal transport.

**g.** Phase diagram of $Nd_{0.8}Sr_{0.2}NiO_2$ derived from nonreciprocal transport. At low magnetic fields and temperatures, the nonreciprocal resistance equals zero, which corresponds to the superconducting state (light red region). When the temperature or magnetic field increases, vortices are driven to a vortex liquid state, and the nonreciprocal transport is dominated by vortex motion (orange region). Under a higher magnetic field and temperature, the sample goes into the paraconductivity state, and the superconductivity is influenced by order parameter fluctuations. The nonreciprocal transport is dominated by the paraconductivity (light blue region). When the superconducting order parameter is totally suppressed, the nonreciprocal transport also vanishes. The boundaries between different regimes are fitted using the 2D G-L formula.

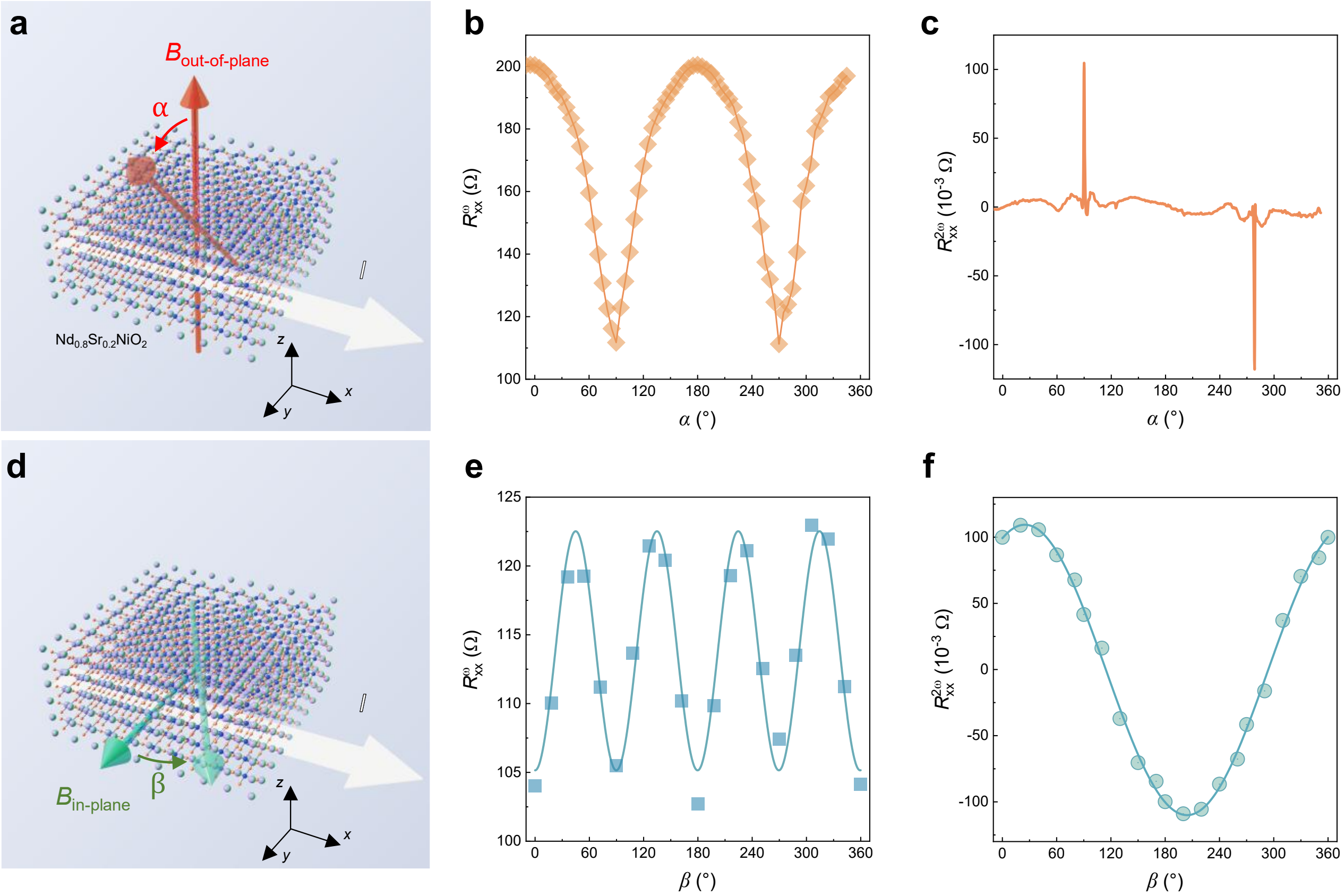

**Figure 3. Angular-dependent linear/nonlinear transport in $Nd_{0.8}Sr_{0.2}NiO_2$. a.** Measurement setup for the angular-dependent transport in the *yz*-plane. The angle α is defined as the angle between the magnetic field and the out-of-plane *z*-axis. **b.** First-harmonic resistance as a function of the *yz*-plane magnetic field direction under a 9 T magnetic field. The first-harmonic resistance shows a two-fold symmetry, which corresponds to the 2D superconductivity in the sample. **c.** Second-harmonic resistance as a function of the *yz*-plane magnetic field direction under a 9 T magnetic field. The nonreciprocal resistance shows a sharp peak around 90° and 270°, which indicates the strong orientational dependence of the nonreciprocal transport. **d.** Measurement setup of the angular-dependent transport in the *xy* -plane. The angle β is defined as the angle between the magnetic field and the in-plane *y-axis*. **e.** The first harmonic resistance as a function of the *xy*-plane magnetic field direction under a 9 T magnetic field. The first harmonic resistance shows a four-fold symmetry. **f.** The second harmonic resistance as a function of the *xy*-plane magnetic field direction under a 9 T magnetic field. The nonreciprocal resistance shows an approximately sinusoidal angular dependence, consistent with the angular separation of the current and magnetic field. The slight deviation of the maximum from 0° may originate from a small residual out-of-plane magnetic-field component.

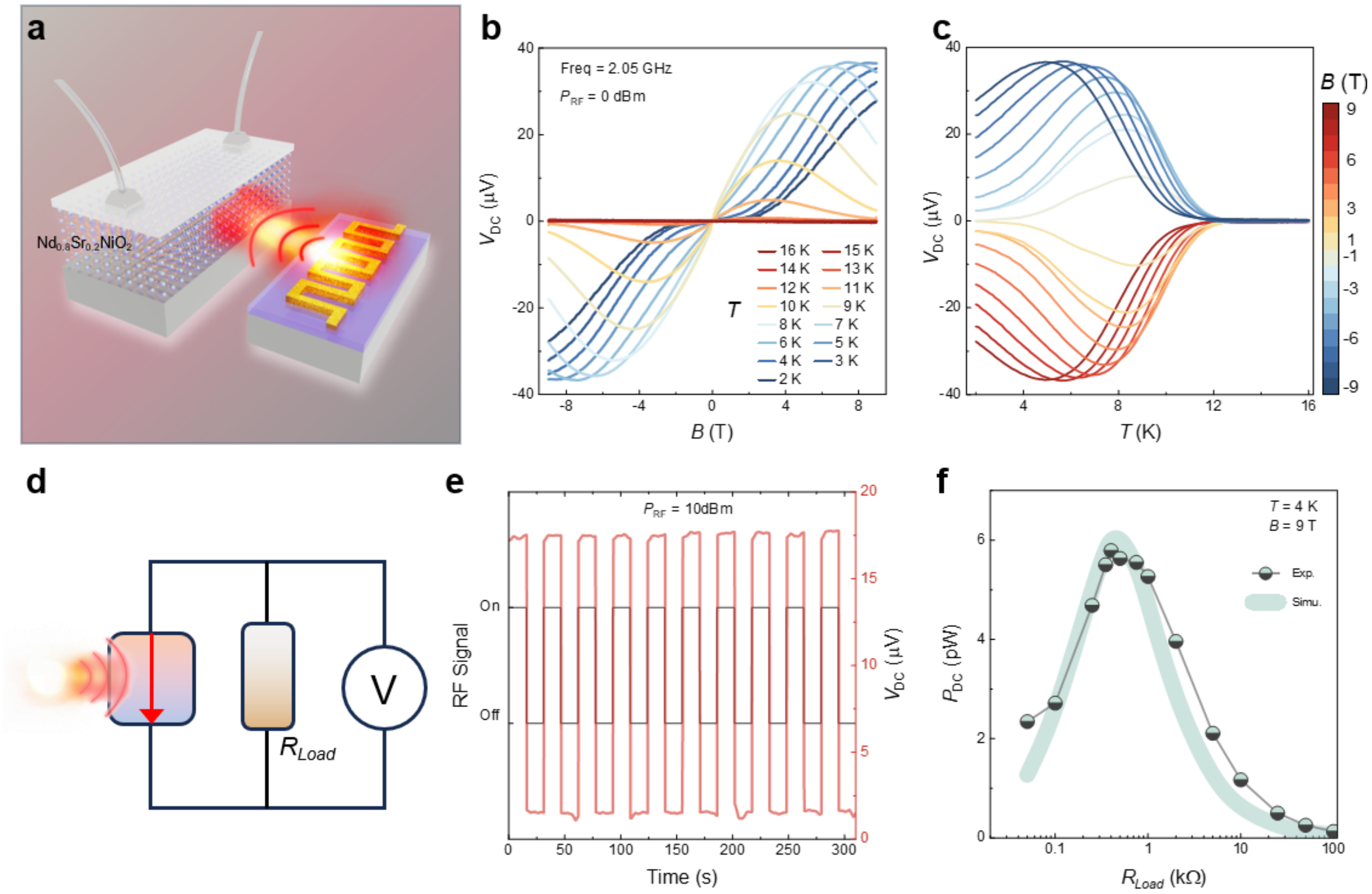

**Figure 4. Superconducting RF rectification in $Nd_{0.8}Sr_{0.2}NiO_2$.** **a.** Schematic of the RF rectification measurement setup. The resistor acts as an RF signal emitter. A nanovoltage meter is connected to the nickelate film to measure the DC response. **b.** RF rectification response of the infinite-layer nickelate film under in-plane magnetic fields with RF signal applied ($P_{RF}$=0 dBm, f=2.05 GHz). **c.** Rectification response versus temperature with RF signal applied under different magnetic fields. The DC response in the sample imitates the nonreciprocal transport behavior measured in the same sample, indicating the same origin of the nonreciprocity and rectification. **d.** A sketch of the rectified power measurement setup. The infinite-layer-nickelate rectenna receives the RF signal and outputs electrical power to the load resistor. By measuring the voltage across the resistor, the output power of the rectenna can be determined. **e.** Dynamic response of the rectenna device under a switching RF signal. The black line corresponds to the switching RF signal, and the red line is the DC response on the sample. **f.** Rectenna output power as a function of load resistance. The output power reaches its maximum when the load resistance matches the sample resistance. The sage green curve is a guideline to the ideal rectified power versus load resistance.

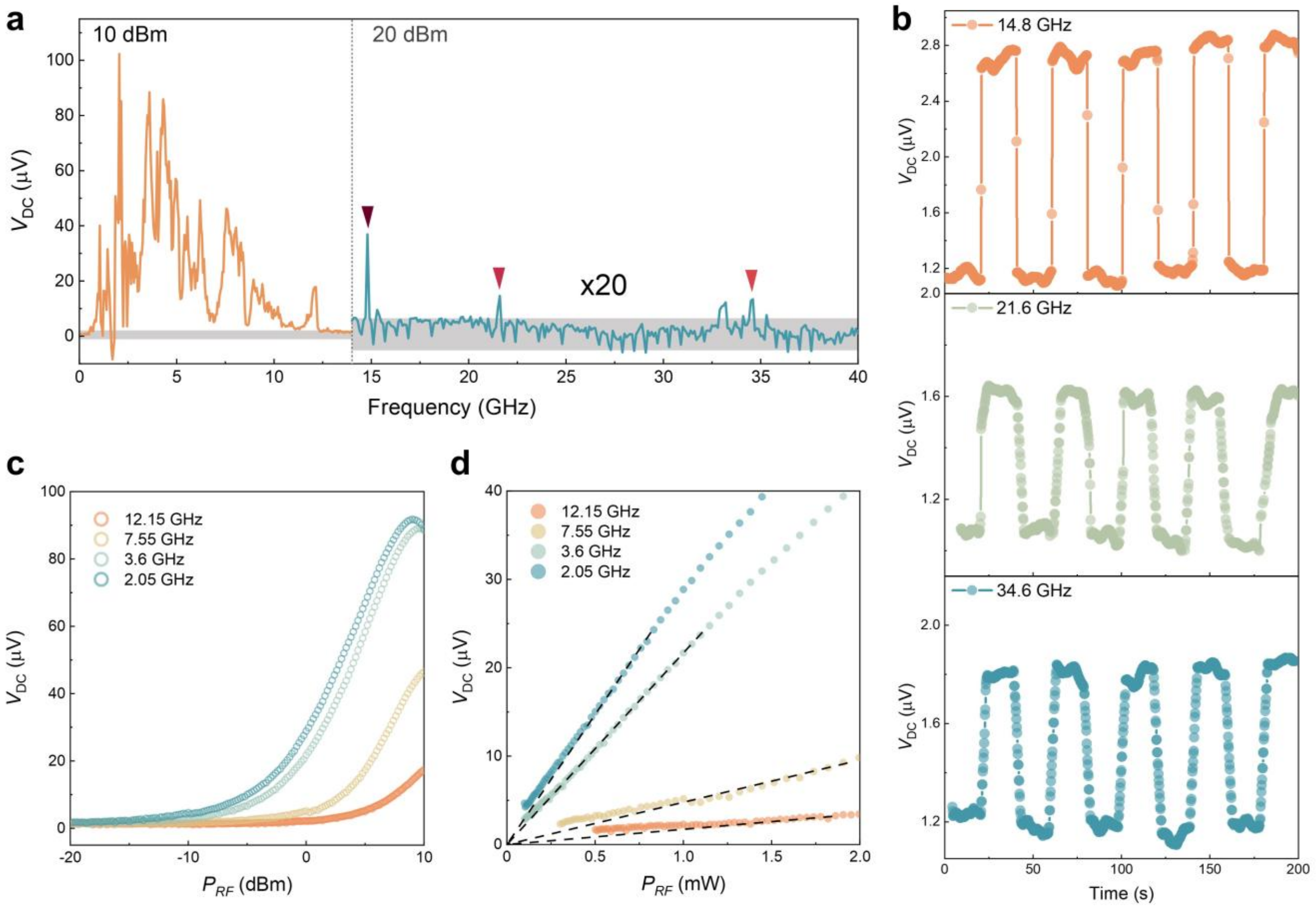

**Figure 5. Broadband RF detection using $Nd_{0.8}Sr_{0.2}NiO_2$ rectenna. a.** Frequency-dependent DC response of the $Nd_{0.8}Sr_{0.2}NiO_2$ rectenna device measured up to 40 GHz. The lower-frequency range from 0.1 to 14 GHz (left of the dotted line) was measured with a 10 dBm RF signal. The higher-frequency range from 14 to 40 GHz (right of the dotted line) was measured with a 20 dBm RF signal, and the DC response is multiplied by a factor of 20 for clarity. The thick grey line indicates the noise background of the measurement. **b.** Dynamic response of the rectenna device under switching RF signals at 14.8, 21.6, and 34.6 GHz with an input power of 20 dBm. Scale bar, 1 μV. **c.** Power-dependent DC response in the $Nd_{0.8}Sr_{0.2}NiO_2$ rectenna at four selected frequencies. **d.** The low-power DC response of the $Nd_{0.8}Sr_{0.2}NiO_2$ rectenna. The dotted lines are linear fits to the response. The deviation from the linear fits indicates the detection limit of the RF power amplitude.